\documentclass[aps,prl,reprint,amsmath,amssymb,nofootinbib,floatfix,raggedbottom]{revtex4-2}
\usepackage{graphicx,bm,xcolor}
\usepackage[hidelinks]{hyperref}
\newcommand{\ED}{{{}^E\!D}}
\newcommand{\dd}{\mathrm d}
\newcommand{\R}{\mathbb R}
\newcommand{\HH}{\mathbb H}

\newcommand{\su}{\mathfrak{su}}
\newcommand{\uu}{\mathfrak{u}}
\newcommand{\aff}{\mathfrak{aff}}
\newcommand{\ff}{\mathfrak f}
\newcommand{\bn}{\bar\nabla}
\newcommand{\WM}{\mathsf W_M}
\newcommand{\WE}{\mathsf W_E}
\newcommand{\iq}{\mathbf i}%
\newcommand{\wbr}{\mathbin{\overset{\wedge}{,}}}
\newcommand{\id}{\mathrm{id}}

\hypersetup{pdftitle={Abelian and Non-Abelian Vacua of the Same Three Gauge Fields},pdfauthor={Thomas Strobl}}
\begin{document}
\title{Abelian and Non-Abelian Vacua of the Same Three Gauge Fields}
\author{Thomas Strobl}
\affiliation{Institut Camille Jordan, Universit\'e Claude Bernard Lyon 1, 43 boulevard du 11 novembre 1918, 69622 Villeurbanne cedex, France}
\date{30 December 2026}
\begin{abstract}
In Yang--Mills--Higgs theory a vacuum only selects which subalgebra of one fixed Lie algebra remains unbroken, so two vacua with all gauge bosons massless carry the same algebra. We show that this rigidity is not a law of gauge theory: a curved Yang--Mills--Higgs theory of three gauge fields and six real scalars can have a vacuum with Maxwell fields and another one with an SU(2) Yang--Mills triplet, near each of which it is exactly a textbook theory. In between, the gauge bosons acquire mass and their self-coupling rises from zero to its Yang--Mills value across an energy-minimizing domain wall.
\end{abstract}
\maketitle
Gauge fields carry an algebra. Photons pass through each other, gluons scatter, and the difference is encoded in the structure constants of the gauge Lie algebra. In Yang--Mills--Higgs (YMH) theory this algebra $\mathfrak g$ is fixed before any vacuum is chosen: a vacuum only selects which subalgebra remains unbroken, and walls between differently broken phases connect subalgebras of one parent \cite{DTVW}. A theory with one vacuum of massless Maxwell fields, $\uu(1)^3$, and another with a massless SU(2) Yang--Mills triplet therefore needs a gauge algebra containing both. The smallest such algebra is $\su(2)\oplus\uu(1)^2$: five gauge fields, two of them massive in each vacuum and only one massless in both, and, in a linear Higgs representation, at least seven real scalars (an SU(2) triplet and two complex singlets). Is this rigidity a law of gauge theory, or a property of the textbook class of models?

\begin{figure}[t]
\centering\includegraphics[width=\columnwidth,trim=0 4.5pt 0 4.7pt,clip]{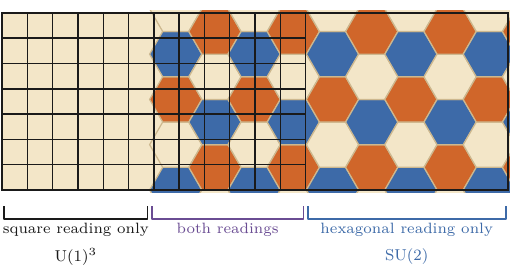}
\caption{Two readings of one tiled wall. A square tiling cannot be continued into one with hexagonal symmetry; likewise, neither textbook gauge theory, U(1)$^3$ or SU(2), extends to the vacuum of the other. The tiling symmetries stand for the two gauge groups, each acting only on its own part of the Higgs target; on the overlap both are present. In curved YMH theory \cite{KS} a single Lie algebroid carries both. Drawn with ChatGPT.}
\label{fig:tiles}
\end{figure}

We show that it is the latter. We construct a model of three gauge fields and six real scalars with two fully unbroken vacua: in each, all three gauge bosons are massless, and there are no further gauge fields. In one vacuum they are Maxwell fields; in the other the same three fields form an SU(2) Yang--Mills triplet (Fig.~\ref{fig:tiles}). On open neighborhoods of the two vacua the theory coincides exactly with the textbook renormalizable U(1)$^3$ and SU(2) theories. It admits an explicit static domain wall, a classical solution interpolating in physical space between the two vacua and saturating a Bogomolny bound on its energy per unit area.

\emph{The model in gauge-invariant variables.} Between the vacua, in the region where the gauge symmetry is completely broken, the model can be written in terms of three gauge-invariant one-forms $\mathcal A^a$ and three neutral scalars $\widehat\varphi^I$:
\begin{equation}\label{eq:unitary}
\begin{aligned}
\mathcal L&=-\tfrac14\bigl|\dd\mathcal A^a+\chi(\widehat\varphi^1)\epsilon_{abc}\mathcal A^b\wedge\mathcal A^c\bigr|^2+\tfrac12m_a^2(\widehat\varphi)|\mathcal A^a|^2\\
&\quad+\tfrac12h_{IJ}(\widehat\varphi)\,\partial_\mu\widehat\varphi^I\partial^\mu\widehat\varphi^J-V(\widehat\varphi).
\end{aligned}
\end{equation}
The first two terms are summed over $a$, $|\cdot|^2$ contracts a form with itself, and $m_a$ are field-dependent masses. The function $\chi$ interpolates between zero, where the vector self-interaction is absent, and one, where it takes its Yang--Mills form. For massive vector bosons, such a scalar-dependent self-coupling is easy to write down. Remarkably, the \emph{underlying gauge theory} extends smoothly to both vacua, where all three vector bosons become massless: near one it is three copies of scalar electrodynamics, near the other SU(2) Yang--Mills theory with a complex scalar doublet and two real singlets.

\emph{A structure constant cannot simply be a field.} This description hides the gauge symmetry and does not extend to the vacua. The naive way to switch the interaction on is to let the structure constants depend on the scalars, $F_{\rm naive}:=\dd A+\frac12f(\varphi)[A\wedge A]_0$, with $[e_a,e_b]_0:=2\epsilon_{abc}e_c$ and a gauge-invariant $f$ rising from zero to one. Under $\delta A=\dd\varepsilon+f[A,\varepsilon]_0$ one finds
\begin{equation}\label{eq:naive}
\delta F_{\rm naive}=f[F_{\rm naive},\varepsilon]_0+\dd f\wedge[A,\varepsilon]_0 .
\end{equation}
The second term destroys covariance exactly where the interaction turns on. Where $f\neq0$, a covariant completion is obtained by treating $fA$ as an ordinary SU(2) gauge field, with gauge parameter $f\varepsilon$. This fails where $f$ vanishes, precisely where the Lie algebra changes its isomorphism class.

\pagebreak
\emph{Field redefinitions that mix gauge fields with scalar derivatives.} In YMH theory, the scalars define a map $\varphi:\Sigma\to M$ from spacetime $\Sigma$ to a Higgs target $M$ on which the gauge algebra $\mathfrak g$ acts. The usual $\mathfrak g$-valued gauge field $A$ can equivalently be viewed as a one-form on $\Sigma$ with values in $\varphi^*E$, where $E=M\times\mathfrak g$. The Lie algebra action defines an anchor $\rho:E\to TM$ sending each generator to its fundamental vector field. Consider
\begin{equation}\label{eq:Witten}
A'=A+\lambda(\varphi)\,D\varphi,\qquad D\varphi:=\dd\varphi-\rho(A),
\end{equation}
with $\lambda$ an $E$-valued one-form on $M$ such that $\WE:=\id-\lambda\rho$ is invertible. This is exactly the condition for an invertible change of variables, since~\eqref{eq:Witten} at fixed $\varphi$ reads $A'=\WE A+\lambda\,\dd\varphi$; then $\WM:=\id-\rho\lambda$ is invertible as well. Such a redefinition keeps the field content and the dynamics, but not the form of the Lagrangian. We call it a Witten transformation: E.~Witten suggested examining such redefinitions for the Abelian example of Ref.~\cite{KS}, which they trivialize for a suitable $\lambda$.

The simplest example is already striking. Take two Abelian gauge fields Higgsed by translations of the Euclidean plane, $M=\R^2$, $E=TM$, $\rho=\id$. For $\lambda=(1-e^x)e_y\otimes\dd y$, the transformation~\eqref{eq:Witten} changes a single component, $A'^y=e^{\varphi^x}A^y+(1-e^{\varphi^x})\dd\varphi^y$. In the new variables the same theory is an ordinary YMH theory with the non-Abelian algebra $\aff(1)$ generated by $\partial_x+y\,\partial_y$ and $\partial_y$, a hyperbolic target, a field-dependent gauge kinetic term, and an equivariant two-form $B'=e_y\,\dd x\wedge\dd y$, whose contribution to the field strength cancels the apparent non-Abelian vector self-interaction. Neither the Lie algebra of a description nor the curvature of its Higgs-target metric is an invariant of the theory.

\emph{The closure: curved YMH theory.} Ordinary YMH theories are not closed under~\eqref{eq:Witten}; curved YMH (CYMH) theory \cite{KS} is. Its data are a Lie algebroid $E\to M$, i.e.\ a bracket $[e_a,e_b]=C^c{}_{ab}e_c$ on sections compatible with the anchor $\rho(e_a)=\rho^i_a\partial_i$, whose structure functions $C^c{}_{ab}(x)$ may vary over the target; a connection $\nabla$ on $E$ with coefficients $\omega^a{}_{bi}$; an $E$-valued two-form $B$ on $M$; positive metrics $g$ on $M$ and $\kappa$ on $E$; and a potential $V$. The connection and the two-form make varying structure functions consistent for propagating scalars.\footnote{In the earlier Lie algebroid generalization of Yang--Mills theory \cite{S04}, $D\varphi=0$ is imposed, so that neither a connection nor a two-form is needed. The scalars are then nonpropagating moduli selecting a particular Yang--Mills theory throughout spacetime.} The field strength and Lagrangian are
\begin{align}
G^a&:=\dd A^a+\tfrac12C^a{}_{bc}A^b\wedge A^c+\omega^a{}_{bi}D\varphi^i\wedge A^b\notag\\[-2pt]
&\quad+\tfrac12B^a{}_{ij}D\varphi^i\wedge D\varphi^j,\label{eq:G}\\
\mathcal L&=-\tfrac14\kappa_{ab}G^a_{\mu\nu}G^{b\mu\nu}+\tfrac12g_{ij}D_\mu\varphi^iD^\mu\varphi^j-V,\label{eq:action}
\end{align}
in signature $(+---)$, with gauge symmetry $\delta\varphi^i=\rho^i_a\varepsilon^a$, $\delta A^a=\dd\varepsilon^a+C^a{}_{bc}A^b\varepsilon^c+\omega^a{}_{bi}\varepsilon^bD\varphi^i$. Gauge invariance holds if and only if \cite{KS}
\begin{equation}\label{eq:compat}
S_\nabla=0,\qquad R_\nabla+\ED B=0,
\end{equation}
and the basic $E$-connections $\ED$ that $\nabla$ induces on $TM$ and $E$ \cite{CF,KS2} preserve $g$, $\kappa$, and $V$ (End Matter). The first condition makes $\nabla$ a Cartan connection \cite{Blaom} and is equivalent to closure of the gauge symmetries \cite{MS}; the second ties its curvature to $B$. Thus $B=0$ forces $\nabla$ to be flat, whereas a flat $\nabla$ may come with $B\neq0$, as in the plane example.

Minimally coupled YMH theory is the case of the action algebroid $M\times\mathfrak g$ with its canonical flat connection and $B=0$. Any flat $\nabla$ locally returns an ordinary YMH theory in a scalar-dependent frame, possibly with an equivariant two-form coupling. Witten transformations preserve the action and the form of its gauge symmetries, with $D'\varphi=\WM D\varphi$ and $G'=\WE G$ \cite{Fischer}, so the transformed data are again compatible. They can remove $R_\nabla$ near any point of $M$, even where the rank of $\rho$ jumps \cite{CMP} (not needed below). Locally, CYMH theories are therefore ordinary YMH theories with two-form couplings, up to Witten transformations. Like Seiberg--Witten maps \cite{SW}, Witten transformations turn an unusual-looking theory into a conventional one; here, however, only locally. Whatever is new must lie in the two-form coupling or in the way the local descriptions fit together (cf.\ Fig.~\ref{fig:tiles}).

\emph{What cannot be redefined away.} The two-form coupling has a covariant three-curvature, $H:=\dd^{\bn}B$ \cite{Fischer,FJKS}, where $\bn_ua:=\nabla_ua-B(u,\rho a)$ for vector fields $u$ on $M$ and sections $a$ of $E$. Unlike $B$, it transforms covariantly, $H'(\WM u,\WM v,\WM w)=\WE H(u,v,w)$. Hence a Witten transformation can remove $B$ only where $H=0$; conversely, $H=0$ on a neighborhood suffices \cite{CMP}. Locally one then recovers ordinary YMH theory without a two-form coupling.

The physical vector self-interaction is encoded in the fibrewise product
\begin{equation}\label{eq:f}
\ff(a,b):=[a,b]-\nabla_{\rho a}b+\nabla_{\rho b}a+B(\rho a,\rho b),
\end{equation}
which transforms as $\ff'(\WE a,\WE b)=\WE\ff(a,b)$. The field strength reads $G=\dd^{\varphi^*\bn}A+\frac12\ff(A\wedge A)+\frac12B(\dd\varphi,\dd\varphi)$. The product $\ff$ need not satisfy the Jacobi identity: its Jacobiator is $\rho^*H$. In a flat description, $\ff$ on parallel sections is the Lie bracket plus $B(\rho a,\rho b)$, so the two-form changes the product only between massive gauge directions. At a fully unbroken vacuum, $\rho=0$ and $\ff$ is the Lie bracket of the unbroken algebra.

The variation of $\ff$ along the Higgs target is governed by $H$:
\begin{equation}\label{eq:Hf}
(\bn_u\ff)(a,b)=H(u,\rho a,\rho b),
\end{equation}
as follows from~\eqref{eq:compat} by a direct calculation. If the right-hand side vanishes along a path, $\bn$-parallel transport identifies the endpoint algebras. A selection rule thus replaces rigidity: \emph{changing between nonisomorphic fully unbroken vacuum algebras requires nonzero $H$ somewhere in between}. The three-curvature also enters the Bianchi identity,
\begin{equation}\label{eq:Bianchi}
\dd^{\varphi^*\bn}G+\ff(A\wedge G)=\tfrac16\,H(D\varphi,D\varphi,D\varphi).
\end{equation}
For Abelian gauge fields and neutral scalars ($\rho=0$, flat $\nabla$), $G=F+\varphi^*B$ and $\dd G=\varphi^*H$: the scalars carry a magnetic current. In 't~Hooft's electromagnetic field strength \cite{tH}, $H$ is a delta function at the Higgs origin; here it is smooth and may be nonzero anywhere.

\begin{figure}[t]
\centering
\includegraphics[width=\columnwidth,trim=0 6.6pt 0 4.1pt,clip]{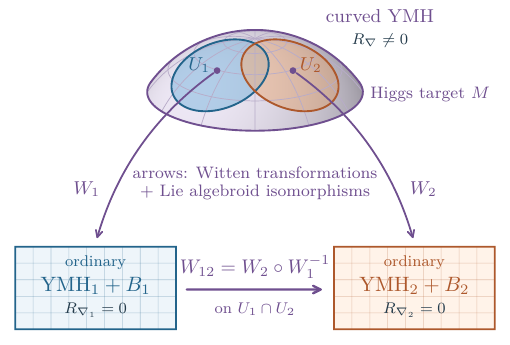}
\caption{Building a curved YMH theory from ordinary ones. As a curved surface is covered by flat charts, the resulting CYMH theory with curved $\nabla$ on $E\to M$ is covered by ordinary YMH descriptions with flat connections $\nabla_i$ and two-form couplings $B_i$. The flattening is a field redefinition, not a coordinate change on $M$. The arrows $W_i$ combine Witten transformations with Lie algebroid isomorphisms; $W_{12}$ matches actions and gauge symmetries on $U_1\cap U_2$. Drawn with ChatGPT.}
\label{fig:atlas}
\end{figure}

\emph{Building theories from ordinary ones.} The local equivalence turns into a construction principle (Fig.~\ref{fig:atlas}): take ordinary YMH theories with equivariant two-form couplings, each defined over all of spacetime $\Sigma$, as flat charts over an open cover $\{U_i\}$ of the Higgs target, with action Lie algebroids $E_i=U_i\times\mathfrak g_i$, canonical flat connections $\nabla_i$, gauge fields $A_i$, and data $(B_i,g_i,\kappa_i,V_i)$. On $U_i\cap U_j$ the charts are identified by a pair $W_{ij}$: a Witten transformation with parameter $\lambda_{ij}$, followed by a Lie algebroid isomorphism $\Phi_{ij}$ from $E_i$ to $E_j$. Together they must carry all data of chart $i$ to those of chart $j$; the gauge fields are then related by $A_j=\Phi_{ij}\big(A_i+\lambda_{ij}(D_i\varphi)\big)$. Since $\Phi_{ij}$ maps not $\nabla_i$ but its Witten transform to $\nabla_j$, the algebras $\mathfrak g_i$ and $\mathfrak g_j$ may differ (cf.\ the plane example). For injective anchors with the same image, $\Phi_{ij}=\rho_j^{-1}\rho_i$.

On triple overlaps the pairs must compose; the $\Phi_{ij}$ then glue the $E_i$ into one Lie algebroid $E\to M$. A partition of unity $\{\psi_k\}$ yields one global theory: on each $U_i$, apply the Witten transformation with parameter $\gamma_i:=\sum_k\psi_k\lambda_{ik}$ to fields and data alike. The results agree on overlaps; the only further condition is that every $\WM(\gamma_i)$ be invertible. Averaging the parameters, not the nonlinearly constrained data, makes compatibility and positivity automatic. Curved YMH theories can thus be assembled from ordinary ones, as from a construction kit.

With two charts, the global theory coincides with chart 1 in the open region where $\psi_2=0$ and with chart 2 in the open region where $\psi_2=1$; only in between can its connection be curved. It must be curved somewhere there if the charts contain fully unbroken vacua with nonisomorphic algebras, which a flat compatible connection would identify by parallel transport. Witten transformations can move this curvature, but not remove it.

\emph{A model.} Take two textbook theories with three gauge fields and six real scalars. U(1)$^3$ rotates three complex scalars $Z^a$ independently; SU(2) acts by right multiplication on $q\in\HH$ and leaves two real singlets $y=(y^1,y^2)$ fixed. Keep open six-balls around their origins $p_\pm$, with Euclidean scalar metrics, standard inner products on the gauge fibres, and $V_\pm=r_\pm^2/2$, where $r_-^2:=\sum_a|Z^a|^2$ and $r_+^2:=|q|^2+|y|^2$. In each vacuum the six scalars have mass one. Explicit formulas and derivations for what follows can be found in the End Matter.

\begin{figure}[t]
\centering
\includegraphics[width=\columnwidth,trim=0 2.9pt 0 1.5pt,clip]{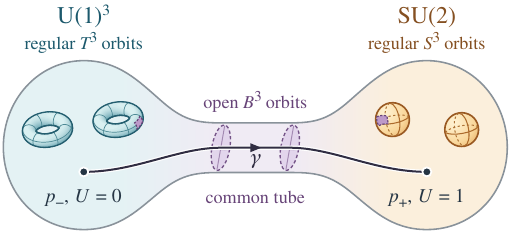}
\caption{The Higgs target. Regular orbits are three-tori on the left and three-spheres on the right. In the central part of the tube, each disk is an entire Lie algebroid orbit, an open ball $B^3$: a patch of a torus in one chart and of a sphere in the other (highlighted). In the wall, the scalars follow $\gamma$ between the vacua $p_\pm$, where $\rho=0$. Drawn with ChatGPT.}
\label{fig:target}
\end{figure}

Extend each ball by a tube, keeping its action Lie algebroid and flat connection. Both tubes are images of one parameter domain $(u,y,\vartheta)$, with $\vartheta^a$ the Abelian phases in one chart and $k:=q/|q|=(1+\vartheta^a\iq_a)/\sqrt{1+|\vartheta|^2}$ in the other, $\iq_a$ being the imaginary quaternion units. Identifying equal parameters glues \emph{open patches} of $T^3$ orbits to patches of $S^3$ orbits. The resulting Higgs target $M$, diffeomorphic to $\R^6$, is covered by two vacuum charts sharing the tube (Fig.~\ref{fig:target}). Only after this base identification do the injective anchors have the same image, and $\Phi=\rho_+^{-1}\rho_-$ glues $E_-$ and $E_+$ into $E\to M$. To carry $\nabla_-$ to $\nabla_+$ we must first apply a Witten transformation with parameter $\lambda$ and then $\Phi$; we find $\lambda$ by matching the parallel frames of the two basic connections on $TM$.

The tube coordinate $u$ agrees with $r_-^2/2$ and $1-r_+^2/2$ on the overlaps with the balls, defining a smooth gauge-invariant function $U$ on $M$. Choose a smooth function $\chi(U)$ with values in $[0,1]$, equal to zero on the first ball and one on the second.

\emph{Matching the data on the tube.} Pulling back the Euclidean metrics on $\mathbb C^3$ and $\HH\oplus\R^2$ along the two tube embeddings gives auxiliary Higgs metrics $\widetilde g_\pm$. The textbook data $(\widetilde g_\pm,0)$ for the Higgs metric and the two-form do not match under the transition $\Phi\circ W_\lambda$.

We first express the SU(2) theory in the Abelian chart. The inverse transition takes $\nabla_+$ to $\nabla_-$ and $\widetilde g_+$ to $\WM^*\widetilde g_+$, with $\ED_-(\WM^*\widetilde g_+)=0$. Crucially, the transformation law for $B$ is \emph{affine} [see~\eqref{eq:em-witten-B}]: the textbook value $B_+=0$ is taken to the $E_-$-valued two-form $C:=\epsilon_{abc}\,\dd_M\vartheta^a\wedge\dd_M\vartheta^b\,e_c^-$, where $\dd_M$ differentiates on the target. Since $\rho_-(e_a^-)=\partial_{\vartheta^a}$, we have $C(\rho_-e_a^-,\rho_-e_b^-)=2\epsilon_{abc}e_c^-$: the $\su(2)$ structure constants reappear as a two-form coupling. As $\nabla_-$ is flat, \eqref{eq:compat} yields $\ED_-C=0$.

We now interpolate between $(\widetilde g_-,0)$ and $(\WM^*\widetilde g_+,\allowbreak C)$: $g_-=(1-\chi)\widetilde g_-+\chi\,\WM^*\widetilde g_+$ and $B_-=\chi C$. By linearity and the gauge invariance of $\chi$, these data satisfy $\ED_-g_-=0$ and $\ED_-B_-=0$, and $g_-$ stays positive. The variation of $\chi$ transverse to the orbits gives rise to $H_-=\dd_M\chi\wedge C$.

The transition back to the SU(2) chart determines $g_+$ and $B_+$ [see~\eqref{em:metrics} and~\eqref{em:Bcharts}]; where $\chi=1$ it returns $(\widetilde g_+,0)$. Thus each chart recovers its textbook couplings on its own vacuum ball. In between, the two-form supplies the fraction $\chi$ of the Yang--Mills self-interaction in the Abelian chart and removes the fraction $1-\chi$ in the SU(2) chart. The fibre metrics $\kappa_\pm$ also match, and both charts admit a common potential.

This completes the construction of a two-chart atlas of the type illustrated in Fig.~\ref{fig:atlas} for our concrete model. It remains to construct the global data of a single curved Yang--Mills--Higgs theory.

\emph{From the two charts to one theory.} The Lie algebroid $E$ has already been glued by $\Phi$. To globalize the fields and couplings, choose a partition of unity $\psi_-:=1-\psi(U)$, $\psi_+:=\psi(U)$ subordinate to the two charts, independently of $\chi$. Whereas $\chi$ affects the physics, $\psi$ merely affects the geometric presentation of the \emph{same} theory. The Witten parameters are $\gamma_-:=\psi\lambda$ and $\gamma_+:=(1-\psi)\lambda_{\rm inv}$, where $\lambda_{\rm inv}=-\Phi\lambda\WM^{-1}$ belongs to the inverse transition; both $\WM(\gamma_\pm)$ are invertible.

We apply these Witten transformations to fields and data in their charts. The results agree under $\Phi$ alone: for instance, $A_\pm+\gamma_\pm(D_\pm\varphi)$ represent a single $\varphi^*E$-valued one-form $A$ on spacetime.

This gives a single Lagrangian~\eqref{eq:action} for $\varphi$ and $A$. The global $H$ is the Witten transform of $H_-$ and vanishes outside the tube. While both chart connections are flat, the global $\nabla$ is curved. On the tube at $\vartheta=0$, the constant frames of $E_\mp$, viewed as local frames of $E$, coincide: $e_a^-=e_a^+=:e_a$. There we find
\begin{equation}\label{eq:mixedR}
\begin{aligned}
H(\partial_u,\partial_{\vartheta^a},\partial_{\vartheta^b})&=2\chi'(u)\epsilon_{abc}e_c,\\
R_\nabla(\partial_u,\partial_{\vartheta^a})e_b&=-\psi'(u)\epsilon_{abc}e_c.
\end{aligned}
\end{equation}
Wherever $H$ is nonzero, Witten transformations cannot eliminate it even locally, unlike $R_\nabla$.

\emph{The three gauge fields.} On the tube there is a basic-parallel orthonormal frame $\widetilde e_a$ of $E$. In any frame, the gauge variation of the components $G^a$ involves precisely the coefficients of the basic connection on $E$. In the frame $\widetilde e_a$ these vanish, so there the $G^a$ are gauge invariant. No basic-parallel frame exists at the non-Abelian vacuum, where this connection reduces to the adjoint action.

The anchor intertwines the basic connections on $E$ and $TM$, so $r_a:=\rho(\widetilde e_a)$ are basic-parallel, as are the transverse coordinate vectors $v_I:=\partial_I$, with $I$ labelling $(u,y^1,y^2)$. Expanding $D\varphi=\dd\widehat\varphi^I\,v_I-\mathcal A^ar_a$ in this frame, with $\widehat\varphi=(U,y^1,y^2)\circ\varphi$, defines the three one-forms $\mathcal A^a$. By the same argument as for $G^a$, now with the basic connection on $TM$, the components $\dd\widehat\varphi^I$ and $-\mathcal A^a$ of $D\varphi$ are gauge invariant as well.

In the frame $\widetilde e_a$, the product~\eqref{eq:f} has components $\ff^a{}_{bc}=2\chi\epsilon_{abc}$, and~\eqref{eq:G} reduces to
\begin{equation}\label{eq:common_G}
G^a=\dd\mathcal A^a+\chi(\widehat\varphi^1)\epsilon_{abc}\mathcal A^b\wedge\mathcal A^c.
\end{equation}
Changing $\psi$ is a Witten transformation. It acts on $D\varphi$ and $G$ in the same way as on their frames, so $\mathcal A^a$ and $G^a$ do not change. The very expression that failed the covariance test in~\eqref{eq:naive} reappears in terms of gauge-invariant fields, and the global Lagrangian~\eqref{eq:action} takes the form~\eqref{eq:unitary} on the tube, without gauge fixing.

\begin{figure}[t]
\centering\includegraphics[width=\columnwidth,trim=0 2.7pt 0 3.7pt,clip]{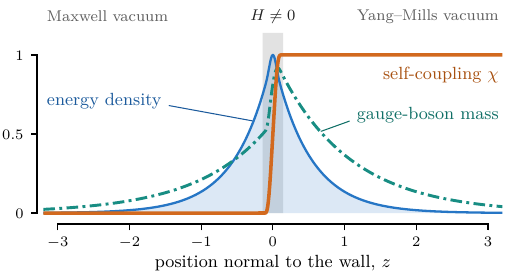}
\caption{A static domain wall in physical space: self-coupling function $\chi$, energy density, and gauge-boson mass versus $z$. The gray band marks the region where $H_{\varphi(z)}\neq0$. None of this depends on $\psi$, in contrast to $R_\nabla$ (Fig.~\ref{fig:profiles}). Drawn with Claude.}
\label{fig:wall}
\end{figure}

\emph{An exact wall.} Choose $V=\frac12|\dd_MU|_g^2$, which recovers both quadratic vacuum potentials. Completing the square gives a Bogomolny bound \cite{Bogomolny} on the wall tension $T$ (energy per unit area), $T\geq|Q|$. The topological charge $Q:=\int\partial_z(U\circ\varphi)\,\dd z$ equals $U(p_+)-U(p_-)=1$ for a wall from $p_-$ to $p_+$.

A static planar wall normal to the $z$ axis saturates this bound. Set $A=0$ and let $\varphi(t,x^1,x^2,z)$ depend only on $z$, following the gradient flow $\partial_z\varphi=\operatorname{grad}_gU$ along the central curve $\gamma$ (Fig.~\ref{fig:target}). Both the field strength and its source, the Higgs current $g(\rho(e_a),D^\mu\varphi)$, vanish, the latter by gauge invariance of $U$.

Although massless in both vacua, all three gauge bosons acquire the same position-dependent mass inside the wall (Fig.~\ref{fig:wall}). Static transverse fields obey a London-type screening equation, as in a superconducting layer. At linear order, the wall reflects transverse gauge waves of small normal momentum and becomes transparent at large normal momentum: a transmitted Maxwell wave emerges as a Yang--Mills wave.

Perturbation theory about either vacuum agrees to all orders with that of the corresponding textbook theory, since the data coincide on open neighborhoods. The wall boundary conditions, however, define a distinct soliton sector with $Q=1$, nonperturbative with respect to either vacuum. Semiclassical quantization about the wall provides perturbative access to the region where the vector self-interaction changes.

\emph{Conclusion.} Gauge theory, with its highly developed methods and precisely confirmed predictions, is the language of elementary particle physics. Curved Yang--Mills--Higgs theories speak it with more freedom: near every point they can be written as ordinary YMH theories with two-form couplings, yet, as our model shows, not all of them can be reduced to textbook theories.

From the CYMH perspective, the Standard Model itself is a very special case: its three-curvature $H$ vanishes identically, a choice that gauge invariance does not require. It remains to be seen whether nature has made the same choice.

\begin{acknowledgments}
I thank Anton Alekseev for remarks on an earlier version of this manuscript, Edward Witten for inspiring discussions in 2016 concerning Ref.~\cite{KS}, and Rafa\l{} Suszek for drawing my attention to Weinstein's tiled-wall example~\cite{Weinstein}, which inspired Fig.~\ref{fig:tiles}.

\noindent\textit{AI Use Disclosure.---}ChatGPT (Astra 6, 6.2, and 6.3) and Claude (Opus 5.5 and 5.6, Fable 5.2) were used as research assistants. Calculations were mostly performed with ChatGPT, editing of the manuscript mostly with Claude. The author guided their work through detailed instructions and iterative scientific discussions, used both systems to cross-check detailed calculations, critically examined the mathematical arguments, and corrected conceptual errors where necessary.
\end{acknowledgments}

\noindent\textit{Data availability.---}The wall profiles were computed from the model specified in the End Matter. No external data were used.

\onecolumngrid
\clearpage
\twocolumngrid
\section*{End Matter}
\setlength{\abovedisplayskip}{4pt plus 2pt minus 1.5pt}
\setlength{\belowdisplayskip}{4pt plus 2pt minus 1.5pt}
\setlength{\abovedisplayshortskip}{2pt plus 2pt}
\setlength{\belowdisplayshortskip}{3pt plus 2pt minus 1pt}
\setcounter{equation}{0}
\renewcommand{\theequation}{E\arabic{equation}}
\ifdefined\theHequation\renewcommand{\theHequation}{E\arabic{equation}}\fi

\textit{Witten transformations.---}A connection $\nabla$ on $E$ induces basic $E$-connections on $E$ and $TM$,
\begin{equation}\label{eq:em-basic}
\ED_ab:=[a,b]+\nabla_{\rho b}a,\quad\ED_av:=[\rho a,v]+\rho(\nabla_va),
\end{equation}
extended naturally to tensors. Compatibility means $S_\nabla=0$, $R_\nabla+\ED B=0$, $\ED g=\ED\kappa=0$, and $\rho(a)V=0$, with the Cartan tensor $S_\nabla(a,b)u:=\nabla_u[a,b]-[\nabla_ua,b]-[a,\nabla_ub]-\nabla_{\ED_bu}a+\nabla_{\ED_au}b$. Under the Witten transformation~\eqref{eq:Witten} the connection becomes $\nabla'_va=\nabla_va+(\ED_a\lambda)(\WM^{-1}v)$. The basic connections on $TM\oplus E$ are then intertwined by $\mathsf W:=\WM\oplus\WE$,
\begin{equation}\label{em:basictransport}
\ED'_a\circ\mathsf W=\mathsf W\circ\ED_a ,
\end{equation}
and the two-form transforms by the affine law
\begin{equation}\label{eq:em-witten-B}
\begin{aligned}
B'(\WM u,\WM v)&=\WE B(u,v)-(\dd^\nabla\!\lambda)(u,v)\\
+[\lambda u&,\lambda v]-\lambda\bigl(\ED_{\lambda u}v-\ED_{\lambda v}u\bigr).
\end{aligned}
\end{equation}
The metrics obey $g'(\WM u,\WM v)=g(u,v)$ and $\kappa'(\WE a,\WE b)=\kappa(a,b)$; $V$ and the Lie algebroid are unchanged \cite{Fischer}. With $\mathsf W_{M,ij}:=\id-\rho_i\lambda_{ij}$ one has $D_j\varphi=\mathsf W_{M,ij}D_i\varphi$. On triple overlaps, composition therefore requires $\Phi_{ik}=\Phi_{jk}\Phi_{ij}$ and $\lambda_{ik}=\lambda_{ij}+\Phi_{ij}^{-1}\lambda_{jk}\mathsf W_{M,ij}$. Averaging over $k$ gives $\gamma_i=\lambda_{ij}+\Phi_{ij}^{-1}\gamma_j\mathsf W_{M,ij}$, so the adjusted fields and data agree under $\Phi_{ij}$. On the graded manifold $T[1]E[1]$ of a Q-bundle formulation \cite{KSchar}, Witten transformations are changes of adapted coordinates, and Fig.~\ref{fig:atlas} depicts a literal atlas.

\textit{The model.---}The vacuum balls are given by $r_\pm^2<2/3$. The tubes are the images of one parameter domain, $(u,y,\vartheta)\in(\frac14,\frac34)\times B^2_{1/10}\times B^3_{1/5}$, under
\begin{equation}\label{em:embeddings}
\begin{aligned}
Z^a&=\sqrt{\tau_a}\,e^{i\vartheta^a},&\tau_a&:=\tfrac{2u}{3}\bigl(1+(E_0y)_a\bigr),\\
q&=s\,k(\vartheta),&s^2&:=2(1-u)-|y|^2,
\end{aligned}
\end{equation}
where $E_0$ has the columns $(1,-1,0)/\sqrt2$ and $(1,1,-2)/\sqrt6$. Thus $r_-^2=2u$ and $r_+^2=2(1-u)$, and the tube meets the balls for $u<1/3$ and $u>2/3$. Identifying points with equal parameters joins the two balls by a solid tube, so that $M\cong\R^6$. On the tube both anchors are injective, and their common image consists of the vectors tangent to the surfaces of constant $(u,y)$. We use $\chi(u)=b(t)/[b(t)+b(1-t)]$, $t=4u-\frac32$, with $b(t)=e^{-1/t}$ for $t>0$ and zero otherwise.

\textit{The Witten transition.---}Let $e_a^\mp$ be the constant frames of $E_\mp$. We regard $\su(2)$ as the space of imaginary quaternions, so that $e_a^+=\iq_a$ and $[\xi,\eta]_0=\xi\eta-\eta\xi$. On the tube, $\rho_-(e_a^-)=\partial_{\vartheta^a}$. In place of $(u,y,\vartheta)$ we may also use $(u,y,k)$ with $k\in S^3$. The group SU(2) fixes $u$ and $y$ and acts by $k\mapsto kg$, so $\rho_+(\xi)=k\xi\in T_kS^3$. Hence $\rho_+^{-1}=k^{-1}\dd_Mk$ and $\Phi(e_a^-)=\rho_+^{-1}(\partial_{\vartheta^a})=k^{-1}\partial_{\vartheta^a}k$.

The parameter $\lambda$ must satisfy $\Phi_*\nabla'=\nabla_+$, where $\nabla'=W_\lambda(\nabla_-)$ is the transformed connection on $E_-$ and $(\Phi_*\nabla')_vb:=\Phi\bigl(\nabla'_v(\Phi^{-1}b)\bigr)$ its transport to $E_+$. For a section $a$ that is constant in its chart, \eqref{eq:em-basic} reduces to $\ED_av=[\rho a,v]$: basic-parallel vector fields are those that commute with the generators. They have the frame $(\partial_I,\partial_{\vartheta^a})$ in the Abelian chart, where $\partial_I$ are the $u$- and $y$-directions, and $(\partial_I,\iq_ak)$ in the SU(2) chart, because left and right multiplications commute. By~\eqref{em:basictransport}, $\WM=\id-\rho_-\lambda$ maps the basic-parallel fields of $\nabla_-$ to those of $\nabla'$, and $\Phi$ leaves them unchanged, since $\rho_+\Phi=\rho_-$. Hence $\WM$ must map the first frame to a combination of the second, with coefficients constant along the orbits. Imposing $\WM=\id$ at $\vartheta=0$, we obtain
\begin{equation}\label{em:WM}
\WM\,\partial_I=\partial_I,\qquad\WM\,\partial_{\vartheta^a}=\iq_ak .
\end{equation}
This determines $\lambda=\rho_-^{-1}\circ(\id-\WM)$ and is also sufficient: the basic connections of $\Phi_*\nabla'$ and $\nabla_+$ on $TM$ have a common parallel frame, and as $\rho_+$ is injective, \eqref{eq:em-basic} recovers a connection from its basic connection. Explicitly, $\lambda(\partial_I)=0$ and $\lambda(\partial_{\vartheta^a})=(\epsilon_{abc}\vartheta^c-\vartheta^a\vartheta^b)\,e_b^-$. Applying the inverse anchors to $\iq_ak$ gives
\begin{equation}\label{em:WE}
\WE(e_a^-)=\rho_-^{-1}(\iq_ak),\qquad\Phi\WE(e_a^-)=k^{-1}\iq_ak .
\end{equation}
The last frame is orthonormal, so the standard fibre metrics match. With $\vartheta:=\vartheta^a\iq_a$, the one-forms $\theta^a$ dual to $\iq_ak$ and zero on $\partial_I$ are given by
\begin{equation}\label{em:theta}
\theta:=\theta^a\iq_a=(\dd_Mk)k^{-1}=\frac{\dd_M\vartheta+\frac12[\vartheta,\dd_M\vartheta]_0}{1+|\vartheta|^2},
\end{equation}
and $\WM^*\theta^a=\dd_M\vartheta^a$. Along the orbits $\WM$ has the eigenvalues $1+|\vartheta|^2$ and $1\pm i|\vartheta|$, so $\WM(\psi\lambda)={(1-\psi)}\id+\psi\WM$ is invertible for all $\psi\in[0,1]$.

For the gauge fields, compare the components of $D_+\varphi=\WM D_-\varphi$ along the orbits. With $A_-=A_-^ae_a^-$ and $\vartheta$, $k$ evaluated on $\varphi$, \eqref{em:WM} gives
\begin{equation}\label{em:calA}
\mathcal A^a\iq_a:=(A_-^a-\dd\vartheta^a)\,\iq_a=kA_+k^{-1}-\dd k\,k^{-1}.
\end{equation}
Each side is gauge invariant in its own chart.

\textit{Local data.---}Interpolating the Euclidean metrics as in the Letter, we obtain, since $\WM^*\theta^a=\dd_M\vartheta^a$,
\begin{equation}\label{em:metrics}
g_-=h+\textstyle\sum_am_a^2(\dd_M\vartheta^a)^2,\quad g_+=h+\sum_am_a^2(\theta^a)^2,
\end{equation}
with $h:=(1-\chi)\sum_a(\dd_M\tau_a)^2/(4\tau_a)+\chi\bigl((\dd_Ms)^2+|\dd_My|^2\bigr)$ and $m_a^2:=(1-\chi)\tau_a+\chi s^2$. For the two-form, evaluate~\eqref{eq:em-witten-B} on coordinate vector fields $v,w$ with constant components, for which its last term vanishes. The commutators $[\iq_ak,\iq_bk]=-2\epsilon_{abc}\iq_ck$ say that $[\WM v,\WM w]=-\WM\rho_-C(v,w)$. Inserting $\WM=\id-\rho_-\lambda$ on the left yields $(\dd^{\nabla_-}\!\lambda)(v,w)-[\lambda v,\lambda w]=\WE C(v,w)$, hence
\begin{equation}\label{em:affine}
B'(\WM v,\WM w)=\WE(B_--C)(v,w):
\end{equation}
the transformation removes exactly $C$. For $B_-=\chi C$, \eqref{em:WE} gives
\begin{equation}\label{em:Bcharts}
B_+=\frac{\chi-1}{2}\,k^{-1}[\theta\wbr\theta]_0\,k .
\end{equation}
As $\WM$ is an isometry from $g_-$ to $g_+$ and $\WM^*\dd_MU=\dd_MU$, both charts give the same $V=\frac12|\dd_MU|^2_{g_\pm}$. In $H_-=\dd_M\chi\wedge C$ the terms quadratic in $B_-$ have cancelled by the Jacobi identity; $\rho^*H=0$, because $\rho(a)\chi=0$.

\textit{Invariant fields.---}In any frame, $\delta_\varepsilon G^a=-\varepsilon^b(C^a{}_{bc}+\rho^i_c\omega^a{}_{bi})G^c$, and $\ED_{e_b}e_c=(C^a{}_{bc}+\rho^i_c\omega^a{}_{bi})e_a$; similarly for $D\varphi$ and the basic connection on $TM$. Components in basic-parallel frames are thus gauge invariant. In the Abelian chart, $e_a^-$ and $(\partial_I,\partial_{\vartheta^a})$ are such frames, $D_-\varphi=\dd\widehat\varphi^I\partial_I-\mathcal A^a\partial_{\vartheta^a}$, and~\eqref{eq:G} with $B_-=\chi C$ reads $G_-^a=\dd\mathcal A^a+\chi\epsilon_{abc}\mathcal A^b\wedge\mathcal A^c$. The global theory arises from it by the Witten transformation with parameter $\gamma_-=\psi\lambda$. By~\eqref{em:basictransport} this takes the two frames to basic-parallel ones, $\widetilde e_a:=\WE(\gamma_-)e_a^-$, $v_I=\partial_I$, and $r_a:=\WM(\gamma_-)\partial_{\vartheta^a}=\rho(\widetilde e_a)$, in which $D\varphi$, $G$, $g$, $\kappa$, and $\ff$ keep their components. This proves~\eqref{eq:common_G} and~\eqref{eq:unitary} for all $\psi$.

In the SU(2) chart the same field strength arises differently. With $\mathcal A:=\mathcal A^a\iq_a$, \eqref{em:calA} reads $A_+=k^{-1}\mathcal Ak+k^{-1}\dd k$, so the Yang--Mills part of $G_+$ is $k^{-1}(\dd\mathcal A+\frac12{[\mathcal A\wbr\mathcal A]_0})k$. Since $\theta(D_+\varphi)=-\mathcal A$, the two-form~\eqref{em:Bcharts} replaces the factor $\frac12$ by $\frac\chi2$, as required by $G_+=\Phi\WE G_-$.

\textit{Explicit global data.---}By~\eqref{em:WM}, $r_a=(1-\psi)\partial_{\vartheta^a}+\psi\,\iq_ak$ on the tube. The frame $\widetilde e_a=\rho^{-1}(r_a)$ is orthonormal, $\ff(\widetilde e_a,\widetilde e_b)=2\chi\epsilon_{abc}\widetilde e_c$, and $g=h+\sum_am_a^2(\alpha^a)^2$ with $\alpha^a$ dual to $r_a$ and zero on $\partial_I$. For $v,w$ from the basic-parallel frame $(\partial_I,r_a)$, we obtain from~\eqref{eq:em-basic} and~\eqref{eq:em-witten-B}
\begin{equation}\label{em:global}
\begin{aligned}
\nabla_va&=\rho^{-1}[v,\rho a],\\
B(v,w)&=\rho^{-1}[v,w]+\chi\widetilde C(v,w),
\end{aligned}
\end{equation}
with $\widetilde C(r_a,r_b):=2\epsilon_{abc}\widetilde e_c$ and $\widetilde C(\partial_I,\cdot):=0$; for $\psi=0,1$ these are the data of the two charts. Equation~\eqref{eq:compat} is now manifest: $S_\nabla=0$ since $\rho$ is injective and a basic-parallel frame exists, and $R_\nabla+\ED B=0$ by the Jacobi identity for $v$, $w$, and $\rho a$, since $\chi\widetilde C$ is basic-parallel.

\begin{figure}[t]
\centering\includegraphics[width=\columnwidth]{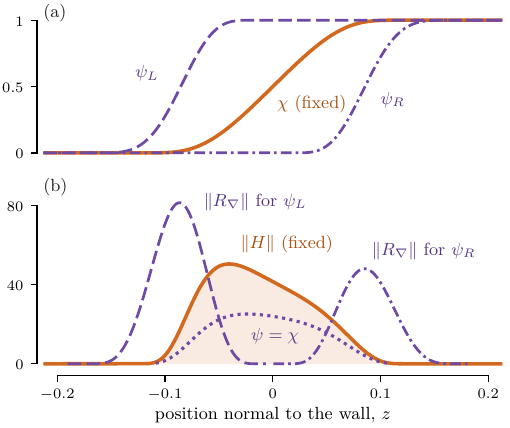}
\caption{Same physics, different geometric presentations. (a) Fixed self-coupling $\chi$ and two partition functions $\psi_L$, $\psi_R$. (b) Curvature norms along the wall, including the choice $\psi=\chi$ (dotted). All share the physical profiles of Fig.~\ref{fig:wall}. Drawn with ChatGPT.}
\label{fig:profiles}
\end{figure}

\textit{Curvature.---}At $\vartheta=0$ we have $\Phi(e_a^-)=k^{-1}\partial_{\vartheta^a}k=\iq_a=e_a^+$, so $e_a^-$ and $e_a^+$ coincide in $E$. This common frame $e_a$ is orthonormal. There $\nabla_{\partial_{\vartheta^a}}e_b^-=-\psi\epsilon_{abc}e_c^-$ by~\eqref{em:global}, while $\nabla_{\partial_u}e_b^-=0$ on the whole tube. This yields $R_\nabla$ in~\eqref{eq:mixedR}, and $H=H_-$, since both maps of $\gamma_-$ are the identity. Along the orbits, $R_\nabla(\partial_{\vartheta^a},\partial_{\vartheta^b})e_c=\psi(1-\psi)\epsilon_{abd}\epsilon_{dcf}e_f$. With $a_0:=g(\partial_u,\partial_u)$ and the common value $m$ of the masses $m_a$ on $\gamma$ ($y=\vartheta=0$), the norms (each set of form indices counted once) are $\|H\|^2=12\chi'^2/(a_0m^4)$ and $\|R_\nabla\|^2=6\psi'^2/(a_0m^2)+6\psi^2(1-\psi)^2/m^4$. Replacing $\psi_1$ by $\psi_2$ is a global Witten transformation with parameter $(\psi_2-\psi_1)\lambda\,[\WM(\psi_1\lambda)]^{-1}$, zero outside the tube. It redistributes $\|R_\nabla\|$ but not $\|H\|$ (Fig.~\ref{fig:profiles}).

\textit{The wall.---}The energy density of~\eqref{eq:action} is $\mathcal E=\frac12|D_z\varphi|_g^2+V+\mathcal E_{\rm rest}$, where $\mathcal E_{\rm rest}\geq0$ collects the squares of $G$ and of the other components of $D\varphi$. As $V=\frac12|\dd_MU|_g^2$ and, by gauge invariance, $\dd_MU(D_z\varphi)=\partial_z(U\circ\varphi)$, it equals
\begin{equation*}
\mathcal E=\partial_z(U\circ\varphi)+\tfrac12|D_z\varphi-\operatorname{grad}_gU|_g^2+\mathcal E_{\rm rest}.
\end{equation*}
For fields periodic along the wall, this gives $T\geq Q$, and $T\geq|Q|$ by reflection in $z$, with equality on the following planar walls.

The curve $\gamma$ is $y=\vartheta=0$, extended radially to $p_\pm$. By~\eqref{em:metrics}, $\partial_u$ is orthogonal there to the other coordinate directions. With $A=0$ and $\varphi(t,x^1,x^2,z)=\gamma(u(z))$, we have $\mathcal E_{\rm rest}=0$ and
\begin{equation}\label{em:wall}
\begin{gathered}
a_0=\frac{1-\chi}{2u}+\frac{\chi}{2(1-u)},\quad\frac{\dd u}{\dd z}=\frac1{a_0},\\
\mathcal E=\frac{a_0}2\Bigl(\frac{\dd u}{\dd z}\Bigr)^2+\frac1{2a_0}=\frac1{a_0},\quad T=\int\!\mathcal E\,\dd z=1,
\end{gathered}
\end{equation}
and $m^2=\frac23(1-\chi)u+2\chi(1-u)$. Since $p_\pm$ are nondegenerate extrema of $U$, nearby gradient lines also join them; $y$ at $u=\frac12$ labels these walls.

\textit{Transverse waves.---}The tube coordinates extend radially into the balls, so~\eqref{eq:unitary} holds near $\gamma$ for all $0<u<1$. On the wall $\mathcal A=0$, so at quadratic order the $\mathcal A^a$ are three Proca fields of the same mass $m(z)$, decoupled from the scalars; the vector self-interaction starts at cubic order. At normal incidence, each tangential component obeys $[-\partial_z^2+m^2(z)]f=k_z^2f$; a boost along the wall extends this to oblique incidence. The barrier $m^2\geq0$ decays exponentially. For $k_z=0$ there is no nonzero bounded solution (integrate against $\bar f$), which implies total reflection as $k_z\to0$; the transmission tends to one as $k_z\to\infty$. Far from the wall, $f$ is a Maxwell or Yang--Mills wave.

\textit{Completeness.---}Let $P$ be the $g$-orthogonal projection onto the orbits in the tube. A Witten transformation with $\lambda=(1-\ell)\rho^{-1}P$, $\ell>0$, stretches $g$ by $\ell^{-2}$ along the orbits. If $\ell$ tends to zero fast enough towards their edges, the orbits become complete, with the same physics. Here it is essential that gauging requires no Killing vector fields \cite{KSgauging}. Adding $(\dd_MF)^2$ to $g$, with a gauge-invariant $F$ diverging towards the missing boundary of the orbit space, completes the latter as well, but changes the physics. The metric $g$ itself is never complete: horizontal lifts \cite{KS2,NS} of a path through regular orbits, from a torus to a sphere, would otherwise yield a diffeomorphism $T^3\cong S^3$ (cf.~\cite[Cor.~1.6]{Equifocal}).

\end{document}